\documentclass[%
reprint,
superscriptaddress,
showpacs,preprintnumbers,
nofootinbib,
 amsmath,amssymb,
 aps,
prb,
]{revtex4-1}

\usepackage[cp1251]{inputenc}
\usepackage{graphicx}
\usepackage{dcolumn}
\usepackage{bm}

\begin{document}


\title{Diagonal exchange interaction in cuprates: why it's important}


\author{V. A. Gavrichkov}
\affiliation{Kirensky Institute of Physics, Siberian Branch of the Russian Academy of Sciences, 660036 Krasnoyarsk, Russia}

\date{\today}

\begin{abstract}

In this paper, we investigate conventional ferromagnetic (FM) superexchange as an alternative to four-spin cyclic exchange for describing spin-wave(SW) dispersion along the boundary of the antiferromagnetic  Brillouin zone (AFM BZ) in the undoped LCO cuprates. Good agreement with the  experimental SW spectra was observed for both types of interaction. However, the underlying justification for cyclic exchange appears significantly weaker than that for conventional diagonal superexchange. We also note the possibility of a usual FM contribution in cuprates with broken   $
x \leftrightarrow y$
symmetry and the curious absence of an AFM contribution to diagonal superexchange in inelastic neutron scattering experiments. The consequences of the alternative description of the SW spectrum with the usual FM contribution for cuprate physics are discussed.
\end{abstract}

\maketitle


\section{\label{sec:intr}Introduction\\}
Inelastic neutron scattering experiments~\cite{Coldea2001, Headings_2010, Temprano_2000, Hafliger_2014} provides us with valuable information about the physics of cuprates for a time resolution of up to $~10^{-13} s$ that is difficult to obtain from any other experiments: NMR and NQR experiments are insensitive to any mechanisms which are faster than $~10^{-8} s$. In particular, some observed features of the SW spectrum in the works~\cite{Coldea2001, Headings_2010} seriously influenced the theory of magnetic properties of undoped cuprates. Along with the measurement of the key ratio $t/U$ in physics of Mott-Hubbard materials, this is a non-zero SW dispersion at the boundary of the AFM BZ, a contribution to which is possible only from the superexchange interaction between with magnetic ions beyond the nearest neighbors. According to the conclusions~\cite{Coldea2001, Headings_2010}, this can only be FM  superexchange interaction. However, here the theory in the form of the simple Hubbard model and its derivatives: the  $t-J$ and $t-t'-J$  models, fails, as they do not incorporate FM exchange interactions. A solution was found by adopting the concept of an unusual four-spin cyclic interaction ~\cite{Takano_1985, Godfrin_1988, Roger_1989} from the physics of solid $^3$He. The calculated SW spectra showed  agreement with the neutron experiment~\cite{Coldea2001}, and subsequent work with this interaction yielded promising results regarding some observed properties of cuprates ~\cite{Toader_2005}. Nevertheless, the achieved results~\cite{Toader_2005} were later subjected to the criticism ~\cite{Raymond_2006}. Further analysis of this approach to the SW spectrum, which has nonetheless became traditional, shows that it does not allow to describe the wide continuum of spectral weight observed instead of the magnon peak at the high energies in AFM cuprates. Subsequently, the cyclic exchange proved useful for understanding specific magnon spectra, where it favors the SW  with wave vectors perpendicular to the direction of the magnetization ~\cite{Ado_2021}, as well as for stabilizing exotic spin textures with complex topology and ability to form a skyrmion crystal ~\cite{Okigami_2026}.

However, in the cuprates, its success in interpreting experimental results appears more compelling than its original  theoretical justification ~ \cite{Roger_1989}. Indeed, oxygen 2$p$ orbitals mix with copper 3$d$ orbitals, resulting in significant orbital overlapping.  In this context, the charge carriers are holes in the extended Zhang-Rice singlet state \cite{Zhang1988} characterized by the $A_{1g}$ - symmetrized two-hole configurations. The assumption of the exchange of virtual holes through isolated oxygen ions and the introduction of a suitable smallness parameter  ~ \cite{Roger_1989}, even before taking into account the strong $p$-$d$  hybridization, cannot be reasonably justified. At the same time, the generalized Hubbard approach ~\cite{Feiner_etal1996, Gavrichkov_2000}, derived from the $p$-$d$ model, unifies two exchange interactions (see Fig. 1(a,c) in the work\cite{Roger_1989}), involving the two different smallness parameters into a single superexchange, and the problem with zero superexchange at the parameter  $U \to \infty$ mentioned there is absent. Consequently, there are no reasons for introducing a cyclic superexchange with a higher(eighth-) order of a perturbation theory in the approaches ~\cite{Feiner_etal1996, Gavrichkov_2000}. This contradiction requires an explanation, since many theoretical approaches to high-$T_C$ superconductivity in cuprates are based on the simple Hubbard model and the $t$-$J$ and $t$-$t'$-$J$ models derived from it.

Previously, using a multielectron approach involving virtual electron-hole pairs (so called exchange loops), we investigated superexchange interactions $J$ in both undoped cuprates and materials containing other transition and rare earth elements, including ones under pressure or optical pumping with characteristic lifetimes  of excited states $ \tau_{ex}\gg  \hbar/J$~\cite{Gavrichkov2017, Gavrichkov2020, Mikhaylovskiy2020, Gavrichkov_2021}. According to our conclusions, diagonal (intra-sublattice) FM superexchange in a simple square lattice of cuprates is impossible due to the equivalence of the $x \leftrightarrow y$  directions ~\cite{Gavrichkov_2025}. As in the work ~\cite{Annet_etal1989}, it  is antiferromagnetic(AFM) with an exchange constant $J(\vec{R}_2)  \approx  - 0.2 \times 10^{ - 2} eV$, but is structurally sensitive. In this case, the inter-sublattice AFM superexchange   $J(\vec{R}_1)  \approx  - 0.1eV$ is consistent with that observed in the work ~\cite{Coldea2001}.

In this paper, we consider conventional diagonal superexchange between next-nearest neighbors as an alternative to four-spin exchange. Since the simple Hubbard model is inadequate here, in the second section we perform calculations of the superexchange within the framework of a generalized Hubbard model, derived from a $p$-$d$ model using the representation of multi-electron Hubbard operators. Within this same representation,  we calculated also the SW spectrum in AFM cuprates and confirmed the non-obvious possibility of identifying (FM or AFM) the diagonal superexchange interaction $J_2$ from the observed non-zero dispersion at the AFM boundary~\cite{Coldea2001}. Such a possibility does indeed exist, despite the small contribution of diagonal superexchange compared to the significantly stronger inter-sublattice AFM superexchange interaction $J_1$. The ratio of the exchange constants of these interactions $J_2/J_1$ in the experiment ~\cite{Coldea2001, Headings_2010} does not exceed a few percent. Our calculations of SW spectrum with diagonal FM superexchange do not show any preference in comparison with the cyclic exchange, but in a case of cuprates they are physically well-justified. In conclusion, the main problem we have encountered - the unusual short-range AFM contribution to the total superexchange is being discussed here, as well as its consequences for the physics of cuprates, especially the effect of the lattice interaction of $A$-holes ($^1A_{1g}$ Zhang-Rice states) in the virtual electron-hole pair on the superexchange. We also reached conclusions regarding the limitations in deriving a key ${t \mathord{\left/ {\vphantom {t U}} \right. \kern-\nulldelimiterspace} U}$  retio based on neutron scattering experiments, as well as regarding the applicability of a combined approach (integrating first-principles and model-based calculations) to high-$T_C$ superconductivity.

\section{\label{sec:II}Diagonal exchange and  SW spectrum in cuprates with the diagonal superexchange\\}

Since the results of calculations of the superexchange in undoped cuprates have already been published in the work~\cite{Gavrichkov_2025}, we will present here only the key points of these studies, which reflect the well-known features of these materials: a small magnitude of charge transfer energy $\Delta \sim$ 1.5$\div$3 eV, strong $p$-$d$ hybridization $t_{pd} \sim$ 1$\div$1.5 eV  and one-site Hubbard repulsion  $U\sim$ 7$\div$10 eV of the holes on the copper ions.

The initial well-known  $p$-$d$ model Hamiltonian is rewritten in a more symmetric representation for the $a$- and $b$- oxygen orbitals, followed by mapping the model to the generalized Hubbard model using an exact representation of the original $a$-, $b$- and $d$- creation and annihilation operators in terms of Hubbard operators. The resulting Hamiltonian differs from the simple Hubbard model by a large number of excited states (spin singlets and triplets in the cuprates) that can compete in energy with the Zhang-Rice states~\cite{Kamimura_etal1990, Eto1991}, as well as by possible (pseudo-)degeneracy effects. The latter is important for studying the interaction of the holes with the lattice. The Hamiltonian can be applied to systems with arbitrary transition-metal ions and, at this stage, does not involve any low-energy approximations.

\begin{figure*}
\includegraphics{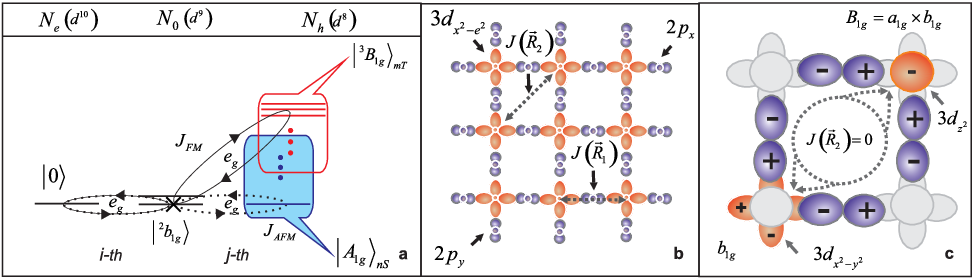}
\caption{(a): A configuration space of the unit cell of CuO$_2$ layer. The cross denotes the occupied one-hole states $\left| {b^s_{1g} } \right\rangle$ in the $N_0 \left( {d^9 } \right)$ sector. Ellipses correspond to the virtual $e_g$ electron - ($A$-,$B$-)hole pairs with the $J_{FM}$ and  $J_{AFM}$ contributions to the total exchange interaction. (b):  A lattice diagram  of the intersublattice $J \left( {\vec R_{h_1} } \right)$ and diagonal superexchange $J\left( {\vec R_{h_2} } \right)$interactions. (c) Zero FM contribution in the diagonal superexchange from virtual electron - $B$-hole pair in the square  CuO$_2$ layer}
\label{fig:1}
\end{figure*}

The effects of strong $p$-$d$ hybridization are already accounted for via an exact diagonalization procedure performed for the electron and hole sectors  of cofiguration  space in the unit cell of the CuO$_2$ layer(see Fig.\ref{fig:1}a). The superexchange interaction
\begin{equation}
\hat H_S  = \hat H_{AFM}  + \hat H_{FM},
\label{eq:1}
\end{equation}
\\
where $\hat H_{AFM}  = -\sum\limits_{fh} {J_{AFM}^{} \left( {\vec R_h } \right)} \left( {\vec S_f \vec S_{f + h}  - {\textstyle{1 \over 4}}\widehat{n}_f \widehat{n}_{f + h} } \right)$
 and $\hat H_{FM}  = -\sum\limits_{fh} {J_{FM}^{} \left( {\vec R_h } \right)} \left( {\vec S_f \vec S_{f + h}  + {\textstyle{3 \over 4}}\widehat{n}_f \widehat{n}_{f + h} } \right)$

with the exchange parameters:
\begin{widetext}
\begin{eqnarray}
J_{AFM} \left( {\vec R_{h} } \right) &=& \sum\limits_{nS} {J_{AFM}^{\left( nS \right)} } (\vec R_{h} ) = \sum\limits_{nS = 1}^{N_S } {{{\left| {t_{}^{nS} \left( {R_{h} } \right)} \right|^2 } \mathord{\left/
 {\vphantom {{\left| {t_{}^{nS} \left( {R_{h} } \right)} \right|^2 } {\Delta _{nS} }}} \right.
 \kern-\nulldelimiterspace} {\Delta _{nS} }}} ,\;\;\Delta _{nS}  = E_{nS}  + E_{{}^1A}  - 2\varepsilon _{b_{1g} } \label{eq:2}  \\
 J_{FM}^{} \left( {\vec R_{h} } \right) &=& \sum\limits_{mT} {J_{FM}^{\left( mT \right)} \left( {\vec R_{h} } \right)}  =  - \sum\limits_{mT = 1}^{N_T } {{{\left| {t_{}^{mT} \left( {R_h} \right)} \right|^2 } \mathord{\left/
 {\vphantom {{\left| {t_{}^{mT} \left( {Rij} \right)} \right|^2 } {2\Delta _{mT} }}} \right.
 \kern-\nulldelimiterspace} {2\Delta _{mT} }}} ,\;\;\Delta _{mT}  = E_{mT}  + E_{{}^1A}  - 2\varepsilon _{b_{1g} }.
\nonumber
\end{eqnarray}
\end{widetext}

arises in the second order of perturbation theory due to a presence of virtual electron-hole pairs, which represented in the Fig.1a as closed double-exchange loops. However, unlike the simple Hubbard model, here the superexchange does not vanish at $U \to \infty$. In Eq.({\ref{eq:2}) the values $t_{}^{nS}$, $t_{}^{mT}$ and  $\Delta _{nS}$, $\Delta _{mT}$ are effective hopping integrals and energy gaps for all possible electron - $A$-($B$-)hole pairs in Fig.\ref{fig:1}a respectively.

The small parameter in Eq.(\ref{eq:2}) can vary depending on the electron-hole pair, and the total superexchange is the sum of all contributions from different virtual pairs. The nature of each contribution (FM or AFM) follows a simple rule~\cite{Irkhin1994, Gavrichkov2020}: if  $S_h   = S_e$ it  is an AFM contribution, in the case of $S_h   = S_e   \pm 1$ it is an FM contribution, where $S_ {e(h)}$  is the spin of the electron and hole in the specific virtual pair [25,38]. Thus, all pairs in Eq.(\ref{eq:2}) with a hole in spin-singlet  $A(B)_{1g}$ - states give an AFM contribution, and pairs with a hole in  ${}^3B(A)_{1g}$
triplet states give an FM contribution. Moreover, according to the results of the work~\cite{Gavrichkov_2025}, superexchange contributions in cuprates can be classified not only by the spin nature of holes but also by their $A$- or $B$- orbital symmetry.

 Indeed
$ J_{AFM}(\vec R_h)=\Delta J_{AFM}^{A_{1g}}(\vec R_h)+\Delta J_{FM}^{B_{1g}}(\vec R_h) $, where

\begin{widetext}
\begin{eqnarray}
\begin{array}{l}
 \Delta J_{AFM}^{A_{1g} } \left( {\vec R_h } \right) = J_{AFM}^{{}^1A_{1g} } \left( {\vec R_h } \right) + J_{FM}^{{}^3A_{1g} } \left( {\vec R_h } \right) \approx \left\{ {\begin{array}{*{20}c}
   {100\begin{array}{*{20}c}
   {}  \\
\end{array}meV,h = 1}  \\
   { - 2\begin{array}{*{20}c}
   {}  \\
\end{array}meV,h = 2}  \\
\end{array}} \right. \label{eq:3} \\
 \Delta J_{AFM}^{{}^3B_{1g} } \left( {\vec R_h } \right) = J_{AFM}^{{}^1B_{1g} } \left( {\vec R_h } \right) + J_{FM}^{{}^3B_{1g} } \left( {\vec R_h } \right) \approx \left\{ {\begin{array}{*{20}c}
   { - 5\begin{array}{*{20}c}
   {}  \\
\end{array}meV,h = 1}  \\
   {0,h = 2}  \\
\end{array}} \right. \\
 \end{array}
\end{eqnarray}
\end{widetext}
just because the $^1A_{1g}$(Zhang-Rice singlet) and $^3B_{1g}$ states are lower in energy than the $^3A_{1g}$ and $^1B_{1g}$ states respectively, and the effective hopping integrals in Eq.(\ref{eq:2}) do not depend on the spin nature of the $A$- and $B$- two-hole states. Due to the stronger $p$-$d$ hybridization $|\Delta J_{AFM}^{A_{1g}}(\vec R_h)| \gg |\Delta J_{FM}^{B_{1g}}(\vec R_h)|$. In particular, under the $x \leftrightarrow y$ symmetry, $\Delta J_{FM}^{B_{1g}}(\vec R_2)=0$ (see Fig.\ref{fig:1}c) and any FM superexchange in the square CuO$_2$ lattice is impossible.

These results are similar to those in the work~\cite{Annet_etal1989} and are the straightforward consequence of the fact that an $A$-hole in virtual electron-hole pairs can reside in ground Zhang-Rice state. The FM contribution is quite insignificant, but the most important subject is that it does not dominate in superexchange with more distant ions, for example in the diagonal superexchange.

\begin{figure*}
\includegraphics{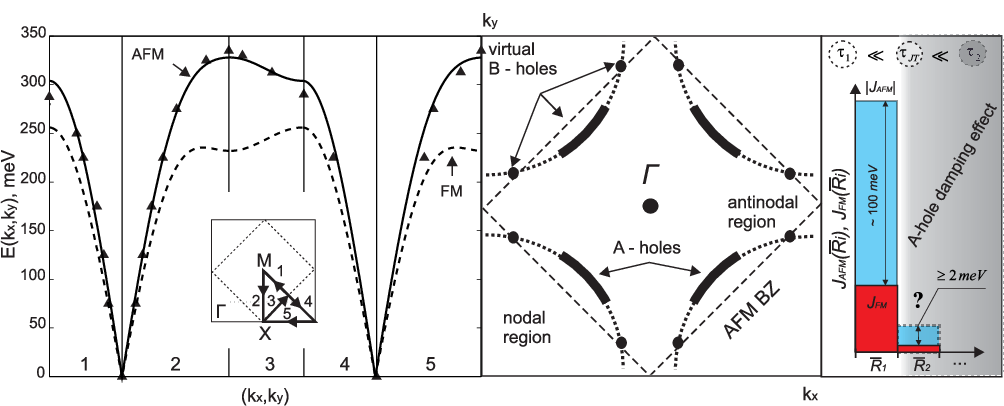}
\caption{(a): SW spectrum calculated using conventional $J_1=-130 eV$ and diagonal AFM $J_2=-10 meV$(- dashed line),  FM $J_2= 10meV$(- solid line) superexchange from Eq.(\ref{eq:5}). The triangles represent experimental SW spectrum ~\cite{Coldea2001} along the $\vec k$-directions of the ZB shown in the inset. (b) The diagram with the FS and pseudogap from the work ~\cite{Hartstein2020a} shows the $\vec k$-directions  with the FM contribution to the diagonal superexchange from virtual $B$-holes. (c) Values of the intersublattice $J_{AFM}(\vec{R}_1)$ (- blue) and $J_{FM}(\vec{R}_1)$ (- red) contributions, and diagonal superexchange are presented corresponding to specific timescales ($\tau_1$ and $\tau_2$, respectively). Here, $\tau_{JT}$ - estimated timescale of the dynamic JT effect. The AFM contribution $J_{AFM}(\vec{R}_2)$ missing in the  neutron experiments~\cite{Coldea2001, Headings_2010} is indicated by a question mark. The expected damping effect from $A$-hole-lattice interaction is a variable gray background at $\tau_1 \ll \tau_{JT} \ll \tau_2$ .}
\label{fig:2}
\end{figure*}

However, experiments investigating the SW spectrum present a different picture ~\cite{Coldea2001, Headings_2010}. To confirm this, we calculated the SW spectrum using the approach ~\cite{Valkov1982, Gavrichkov_2026} based on the representation of spin operators through Hubbard operators

\begin{eqnarray}
S_f^ +   &=& \sum\limits_{M =  - S}^S {\gamma _S \left( M \right)X_f^{M + 1,M} } \label{eq:3} \\ 
S_f^z  &=& \frac{1}{2}\sum\limits_{M =  - S}^S {\gamma _S^2 \left( M \right)\left( {X_f^{M + 1,M + 1}  - X_f^{M,M} } \right)}
\nonumber
\end{eqnarray}
with $\gamma _S \left( M \right) = \sqrt {\left( {S - M} \right)\left( {S + M + 1} \right)}$
and compared it with that observed in the works~\cite{Coldea2001, Headings_2010}. As the initial point we take the usual Heisenberg hamiltonian (\ref{eq:1}). Our goal here is to confirm or refute the conclusions regarding the existence of a FM diagonal superexchange, given that our calculations strongly suggest an AFM nature. Following the approach ~\cite{Valkov1982}, we employed the Green's function approach with
\begin{equation}
D_M^F \left( {t - t'} \right) =  - i\theta \left( {t - t'} \right)\left\langle {\left[ {X_f^{M + 1,M} \left( t \right),S_m^ -  \left( {t'} \right)} \right]} \right\rangle
\label{eq:4}
\end{equation}
to derive the expression for the SW spectrum within Tyablikov's decoupling approximation:
\begin{equation}
E_ \pm   =  \pm \left| {\left\langle {S_{}^z } \right\rangle } \right|\sqrt {{{\left\{ {z\left( {J_1  - J_2 } \right) + J_{2k} } \right\}^2 } \mathord{\left/
 {\vphantom {{\left\{ {z\left( {J_1  - J_2 } \right) + J_{2k} } \right\}^2 } 4}} \right.
 \kern-\nulldelimiterspace} 4} - J_{1\vec k}^2 }
\label{eq:5}
\end{equation}
where the Fourier components for the inter-sublattice and diagonal contributions to superexchange are equal to $J_{1\vec k}  = J_1 \sum\limits_{ h_1 } {e^{i\vec k\vec R_{h_1} } }$ and $J_{2\vec k}  = J_2 \sum\limits_{h_2} {e^{i \vec k\vec R_{h_2} } }$

The indices $\vec R_{h_1}  = \vec l - \vec m$ and $\vec R_{h_2}  = \vec f - \vec m$   range over all nearest neighbors and next-nearest neighbors respectively, where the indices $\vec f$ and $\vec m$ belong to the same magnetic sublattice, and the indices $\vec l$ and $\vec m$ belong to different ones. A comparison with the observed SW spectrum~\cite{Coldea2001} (see Fig.\ref{fig:2}a) entirely refutes our conclusions about the dominance of AFM superexchange and confirms the presence of a diagonal FM superexchange. This contradiction has interesting consequences for a superexchange in the cuprates without invoking the cyclic four-spin interaction.

\section{\label{sec:III} Discussion and conclusions\\}

So why is the answer to the question about the origin of the diagonal superexchange significant? Firstly, this can be understood by referring to the theoretical works that combine model-based and first-principles approaches to the single investigation. The former are needed to study the high-$T_C$ superconducting mechanism, while the latter allows to operate more confidently with the model parameters. For instance, in the work ~\cite{Wan2009}, the exchange constant $J$ was evaluated from magnetic force theorem~\cite{Liechtenstein_1987} based on the electronic structure calculated within the $LDA$+$U$ approach~\cite{Anisimov_1991}, while the dependence $T_C(J)$ was calculated within a framework of the $t$-$t'$-$J$  model. However, in the one derived from the simple Hubbard model there is no FM contribution to superexchange. This may be why there isn't any dependence $T_C(J)$ in the work.

A second, equally important proposition concerns the estimation of the key $t/U$ ratio in the physics of strongly correlated materials as a whole. In generalized approaches, all possible virtual electron-hole pairs contribute to the superexchange, each with its own specific $t/U$ ratio. The method of determining the  relation $t/U$ from neutron scattering has its limitations associated with the smallness of the contributions from virtual electron-hole pairs in excited states. Nevertheless, FM  diagonal exchange in cuprates can only occur through the involvement of the virtual holes specifically within excited  ${}^3B_{1g}$ two-hole states in the CuO$_2$ layer with broken $x \leftrightarrow y$ symmetry Fig.\ref{fig:1}c.

Finally, the most important subject is that the FM diagonal superexchange matches the observed SW spectrum as well as the cyclic exchange interaction (see Fig.\ref{fig:2}a). However, unlike the latter, it is well-grounded in the physics of the cuprates. In the approach based on the initial $p$-$d$ model, the ground  state to which the superexchange corrections are calculated is already constructed taking into account the strong $p$-$d$  hybridization, charge transfer energy $\Delta$ , and Hubbard repulsion $U$.
As a consequence, the results of the superexchange calculations do not contain the shortcomings indicated in the early approaches. For example, there is no limit  $\left. J \right|_{U \to \infty }  \to 0$, and two types of superexchange with different smallness parameters, shown in the Fig.1(a,c) of the work~\cite{Roger_1989} are unified into a single description.

Comparing the results of the calculation of superexchange with the conclusions of the work  ~\cite{Hartstein2020a}, where   $\vec k$ regions with a pseudogap on the FS in the antinodal direction of the BZ of doped cuprates are determined, we also do not see an AFM contribution to the diagonal superexchange from $A$-holes in the same states in undoped cuprates (see Fig.\ref{fig:2}b).

Based on the observed large isotope effect ~\cite{Khasanov_2008} across a wide range of cuprate composition, the strong damping of AFM diagonal superexchange in Fig.\ref{fig:2}c can be explained by interaction virtual $A$-holes with the lattice. Due to the higher time $\tau _2  \gg \tau _1$ ($\tau _2  \sim {\hbar  \mathord{\left/
 {\vphantom {\hbar  {J(\vec{R}_2) }}} \right.
 \kern-\nulldelimiterspace} {J(\vec{R}_2) }} \sim 10^{-13} s$) of AFM superexchange interaction with diagonal neighbors, the lattice of CuO$_2$ layer effectively interacts with the $A$-holes in the electron-hole pair on more distant ions. This is indirectly supported by the characteristic timescales $10^{ - 12} s < \tau  < 10^{ - 14} s$  observed in the isotope effect ~\cite{Temprano_2000}. The interaction depends on both the orbital and spin nature of the hole.  This is possible in the dynamic Jahn-Teller (JT) effect at optical frequencies $\sim 10\div 100$ $THz$, but not with the usual interaction at phonon frequencies   $\sim 1$ $THz$ and retardation effects in the superexchange ~\cite{Valiulin_2022}.

 Here the physics is similar to the well-known effects of Coulomb interaction in cuprates. The "instantaneous" Hubbard's interaction $U$  determines the magnitude of the Mott-Hubbard gap, and the small average concentration of $A$-holes $\sim \left( {{t \mathord{\left/
 {\vphantom {t U}} \right.
 \kern-\nulldelimiterspace} U}} \right)^2$ maintains
 the dielectric state of the undoped cuprates. In this context,  the "instantaneous" value of the $A$-hole-lattice interaction ($\tau_{JT} \ll \tau_2 $) determines the damping effect in $J_{AFM}(\vec{R}_2)$ superexchange ~\cite{Gavrichkov2022}, and a pseudogap phenomena in doped cuprates. The small average $A$-holes concentration in the dynamic JT effect ($\tau_{JT} \gg \tau_1$) maintains the initial magnitude of the $J_{AFM}(\vec{R}_1)$.

Due to the absence of any structural features at temperatures below  $T_s\sim 530 K$(in LCO), it can be concluded that undoped cuprates are in a lattice-disordered state with the fluctuation timescale $\sim 10^{-13} s$. This is in line with the conclusion drawn from the neutron diffraction study~\cite{Hafliger_2014}: "...these important renormalization effects indicate that models based on a static lattice may be insufficient for a full description of the electronic and magnetic properties of cuprates...".

\begin{acknowledgments}
The work paper was carried out  with the support of the RSF grant No. 27-12-00070.
\end{acknowledgments} $\\$

\bibliography{my}
\end{document}